# MAGIC: A Magnetically Actuated General-Purpose Integrated Capsule Robot

**Lailu Li[1], Tinghua Zhang[2], Wentao Shi[2], Sishen Yuan[2], Wu Yuan[2,*] and Hongliang Ren[2,*]**

[1]Harbin University of Science and Technology, Harbin, China.
[2]The Chinese University of Hong Kong, Hong Kong SAR, China.

[*]Corresponding authors.

## Abstract

Capsule-based optical coherence tomography (OCT) requires a moving beam and a stable view of the tissue. We developed MAGIC, a tethered capsule robot that uses one rotating external magnet to drive both anchoring and OCT scanning. Within a 13-mm-diameter housing, two opposed clutches select the anchoring legs or an axial cam according to the direction of rotation. The spring-mounted optical head oscillates for either rotation direction. With a 0.5-mm spring, reducing magnet separation from 65 to 50 mm approximately doubled the angular excursion. We acquired in vivo OCT sequences from the colon and vagina of one pig and compared the images with histological sections from the same sites. We rendered 100 consecutive frames per site as sector volumes to visualise depth-dependent backscatter across sweeps. In vivo OCT of a human little finger showed differences in apparent feature width between forward and return sweeps. In excised porcine small intestine, peak withdrawal resistance with the legs fully extended was 2.5 to 2.6 times that with the legs retracted. In a separate fluidic configuration, the capsule delivered dye and aspirated mucus. These experiments demonstrate in vivo OCT scanning and quantify anchoring resistance ex vivo using a shared magnetic drive.

## Introduction

Capsule endoscopy captures views of the intestinal wall as the device travels through the lumen[1,2]. In optical coherence tomography (OCT), the instrument acquires each cross-section one depth profile at a time. Motion of the capsule during a sweep changes the position of each profile relative to the tissue.

Two motions determine how a capsule samples the wall. The first is the displacement of the housing relative to the mucosa. The second is the motion of the beam relative to the housing. If the housing slips, successive cross-sections can pass through different sites even when the scanner repeats its trajectory. If the housing remains fixed, changes in beam speed still alter the lateral spacing of depth profiles acquired at a constant rate. A force measurement can address the first problem only indirectly, and gives no measure of the second.

Magnetic guidance offers a way to move a capsule without placing a propulsion motor inside it[3,4,5]. A single permanent magnet can manipulate the pose of a device or support a tethered capsule against gravity[6,7]. Internal mechanisms can also use the field to anchor a device or to select between anchoring and release of a payload[8,9]. An imaging head presents a different mechanical load. The anchor must oppose motion, whereas the head must reverse direction repeatedly, ideally without rotating the tether.

Tethered OCT capsules have acquired cross-sectional and en face images of the oesophagus, including in unsedated patients[10,11,12]. Motorized beam steering and miniature fibre probes address important constraints on coverage and optical resolution[13,14,15]. If a magnetic drive replaces the distal scanner motor, however, the angle of the external magnet need not track the angle of the optical beam. Spring deformation, drive distance and load now enter the image formation process.

Magnetic endoscopes already use an external field to turn a reflector for programmable OCT imaging[16]. In magnetic capsules for drug delivery and sampling, changes in drive frequency can separate motion of the capsule from actuation of a valve[17]. An anchored scanner faces a different constraint. The field must continue to move the optics while the capsule maintains contact with the wall. This raises the question of which motions can share a drive and which must be isolated mechanically.

A rotating field offers two ways to drive these motions. A freely rotating magnet can transmit torque through a clutch, whereas a magnet restrained by a spring can oscillate as the field turns. Combining the two responses raises a control problem. Reversing the external magnet changes the torque transmitted through the clutches and also changes the sequence of fields that the scanner experiences. A useful drive distance must supply enough torque for the selected cam while keeping the head trajectory reproducible.

We built a capsule in which the direction of rotation of an external magnet selects the mechanical output. We measured how the distance to the magnet affected beam steering and how leg extension affected resistance to withdrawal in excised intestine. We tested the scanner in vivo on a human fingertip and at two porcine sites, the colon and vagina. We examined cross-sectional contrast at the two porcine sites alongside histological sections and assembled each sequence into a sector view. To assess whether both passes of the scanner could contribute to a single image, we aligned forward and return sweeps at one depth interval and tested the alignment at another.

# Results

## Direction selects the mechanical output

The magnetically actuated general-purpose integrated capsule robot (MAGIC) measured 45 mm in length and 13 mm in diameter. The assembled prototype weighed 4.922 g (Fig. 1 and Supplementary Fig. S1). An external permanent magnet (EPM) drove a radial internal permanent magnet (IPM) between two opposed clutches. The distal head carried a separate pair of smaller magnets and a flat spiral spring. The optical configuration used a fibre connected to an external OCT instrument. An alternative configuration carried three capillary tubes connected to a pump.

In a separate configuration we replaced the optical fibre with fluid lines to examine access to the luminal surface through the same head (Fig. 1c and Supplementary Fig. S5). Blue ink stained the excised intestine near the capsule, and aspiration recovered mucus in a collection reservoir. These observations establish passage through the channels. We did not measure the delivered dose or test how clearing mucus affected the OCT signal.

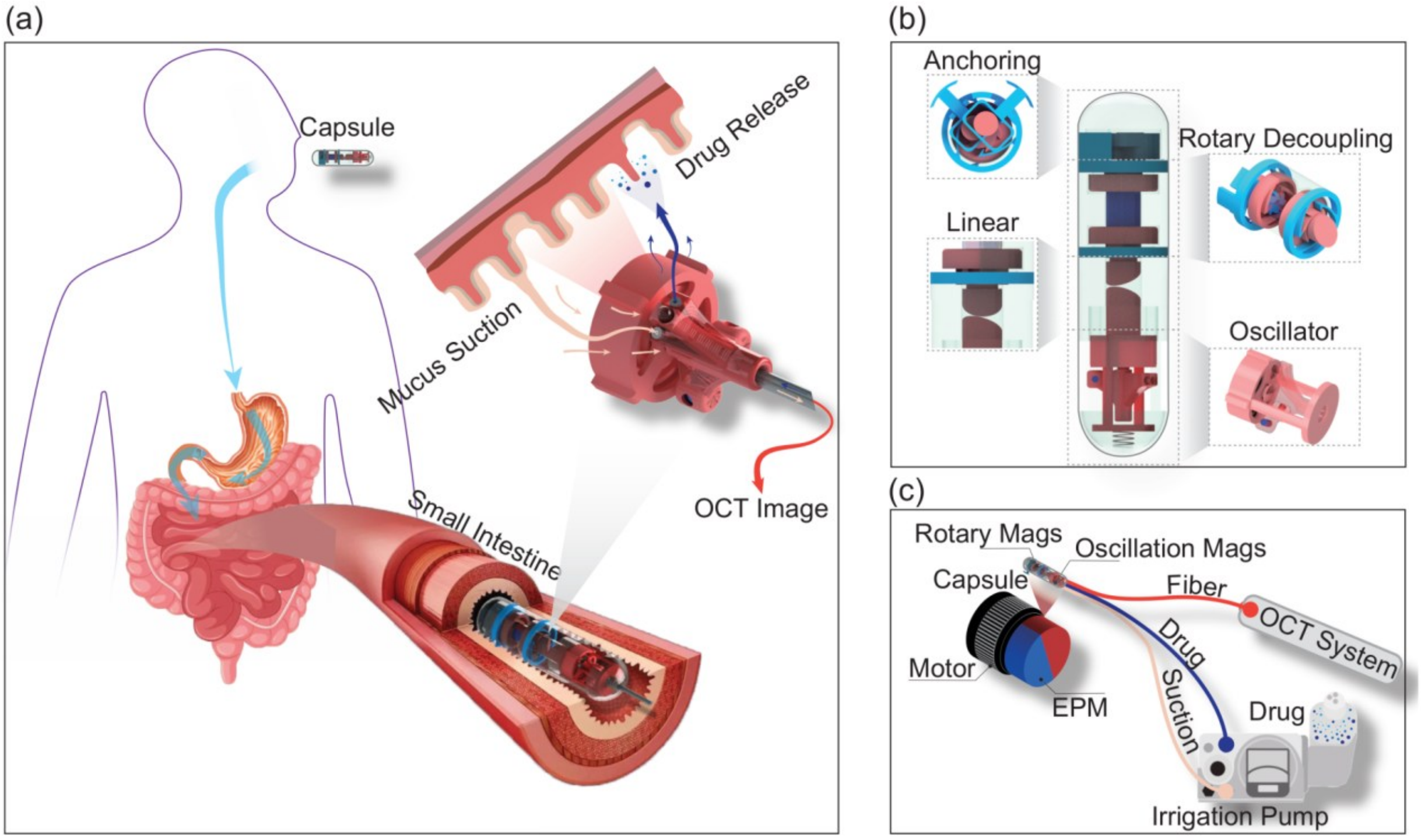

**Fig. 1 | A shared magnetic drive for holding and scanning.** **a,** Intended operating sequence and local access to a luminal wall. The anatomical illustration depicts a proposed use, not a human gastrointestinal experiment. **b,** Arrangement of the anchor, axial drive, clutches and oscillator. **c,** External drive and service connections. The optical fibre and fluid lines illustrate alternative head configurations. Labels referring to drug delivery denote a proposed application; the fluid circuit was separate from the imaging configuration.

The drive acts on two magnet assemblies (Fig. 2a,b). The transmission magnet rotates about the capsule axis. In the head, two smaller magnets have opposite orientations and sit on either side of the spring axle. As the external magnet turns, the balance of magnetic moments about the axle changes. The spiral spring resists rotation and draws the head back as the driving moment falls. The fibre tip sweeps back and forth while the external magnet continues to turn in one direction.

The transmission uses a pair of intermediate wheels to separate the two senses of rotation. Each intermediate wheel carries pawls facing the rotor and ratchet teeth facing the housing. On the driven side, the rotor teeth catch the pawls and turn the intermediate wheel. The housing pawls bend out of the way as its teeth advance. On the opposite side, the housing pawls hold the intermediate wheel while the rotor teeth pass its pawls. Reversing the field exchanges these roles.

In the orientation shown in Fig. 2b, clockwise rotation drives the left output for anchoring. Counterclockwise rotation drives the right output for axial motion. The holding pawls allow the inactive wheel to retain its position as the other wheel advances. The optical head remains responsive to the field in both directions. Thus the operator can change the active cam by reversing the drive, but cannot independently set the beam angle.

## Cam travel and the loads at reversal

On the axial side, the rotating face cam pushes a follower attached to the head assembly (Fig. 2c). The guide rail constrains the head to translate along the capsule axis. A compression spring keeps the faces in contact as the cam descends. One revolution gives a 3-mm rise and return. Even at constant shaft speed, the head moves most rapidly near mid-stroke and slows at each end. Cross-sections recorded at equal time intervals would consequently have unequal axial spacing.

On the anchoring side, each eccentric cam runs inside a rectangular guide on a leg (Fig. 2d). The two eccentrics are set a quarter-turn apart. Each has an offset of 1.5 mm and gives its follower 3 mm of travel.

The guides convert the component of cam displacement along each leg into radial motion. The equal nominal strokes of the axial and radial mechanisms conceal a difference in the loads that the transmission must overcome.

The axial spring stores 0.36 mJ at maximum compression. The calculated peak spring torque is 0.234 mN m and occurs away from the point of maximum compression (Supplementary Fig. S2). For an anchoring leg, the torque depends on both the wall reaction and the moment arm of the eccentric. A constant radial load of 1 N on a single follower would require up to 1.5 mN m. This example illustrates how strongly the torque demand can change with the external load.

The difference matters at reversal. If the newly selected cam presents a large resisting torque, the rotor can fall out of step with the field and intermittently advance the more lightly loaded side. The pawl orientation by itself cannot predict the load at which this occurs. We therefore evaluated the available input torque and the resistance to withdrawal separately.

## Reducing magnet separation changes the equilibrium path

The head geometry determines how the two magnets move as the spring bends. Preliminary calculations varied the length of the magnet supports from 3 to 6 mm and their included angle from 20 to 120° (Supplementary Fig. S3). We used a 5-mm support and a 60° angle for the design. For this geometry, changing the distance to the drive alters the field sampled by both head magnets over a revolution.

We followed the equilibrium closest to the preceding shaft position as the field rotated. Repeating this calculation with decreasing driver angle allowed us to ask whether a given orientation of the external magnet selected the same head position on the two paths.

We calculated the equilibrium angle of the head over one revolution of the EPM using a reduced model of spring deformation and magnetic interaction. At centre separations of 80 and 65 mm, the predicted peak-to-peak excursions were 28.1° and 49.5°, respectively. Tracing the local energy minimum from opposite ends of the revolution gave the same branch at both separations (Fig. 2e).

At 50 mm, the forward continuation spanned 85.7°, but three of the 361 sampled driver angles admitted more than one minimum. At 40 and 35 mm, this count increased to 25 and 63. At the same driver angle, the two continuation paths differed by as much as 116.6° and 149.5°, respectively (Fig. 2f; Supplementary Table S2). Moving the EPM closer thus increases the predicted angular range but can make the position depend on the preceding state. These paths describe equilibria, not measured switching angles.

The apparent onset of path dependence at 50 mm was sensitive to the mechanical discretization. Refining the set of spring poses changed the calculated angle by as much as 2.60°, exceeding the 1.62° maximum difference between the two paths at this distance. At 40 and 35 mm the corresponding changes on refinement were below 0.6°. The large path differences at these shorter distances persisted under refinement, although the calculation cannot determine when a moving head would jump between equilibria.

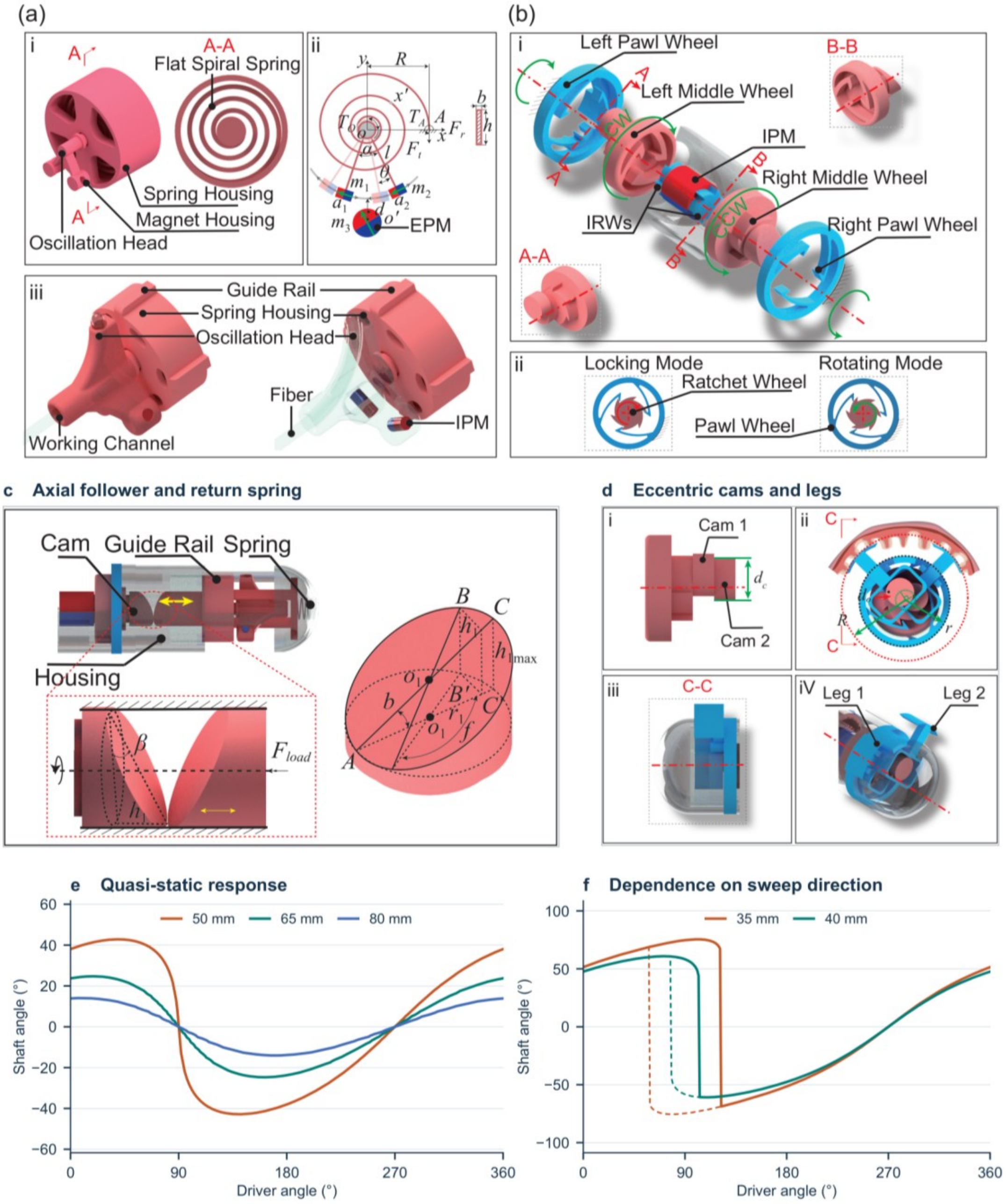

**Fig. 2 | Mechanical routing and the predicted scan trajectory. a,** Oscillation head, spiral spring, paired magnets and fibre channel. **b,** Opposing pawls and ratchet wheels route rotation to opposite sides of the transmission. **c,** Axial follower, guide rail, return spring and face-cam geometry. **d,** Eccentric pair (i), leg guides (ii), section (iii) and deployed assembly (iv). **e,f,** Calculated shaft angles at five centre separations. Solid and dashed lines follow increasing and decreasing driver angle, respectively, with 361 positions per curve. Coincident branches overlap. Lines connect selected equilibria, not the dynamics of a jump.

## Angular excursion depends on spring thickness and distance

We first measured torque on the constrained transmission magnet, before applying the field to the oscillating head. At 65 mm, the torque changed sign over a revolution and reached a recorded maximum of 5.06 mN m (Fig. 3a,b). The torque traces were similar across drive rates from $\pi$ to $10\pi$ rad $s^{-1}$. In contrast, the peak fell to about 2.1 mN m at 85 mm. These measurements characterize the input to the transmission, not the torque delivered at a leg or at the optical head.

The two comparisons in Fig. 3b answer different questions. Varying the drive rate at fixed separation had little effect on the shape of the torque curve. Increasing the separation from 65 to 85 mm reduced the peak by about 58%. The fixed magnet in this test experienced the full range of relative orientations. A rotor following a moving field would instead develop torque according to its instantaneous angular lag.

The oscillator showed a different sensitivity to drive rate (Fig. 3c–f). With a 0.5-mm spring and an EPM speed of $10\pi$ rad $s^{-1}$, the measured excursion was approximately 50° at 50 mm and 25° at 65 mm. With a 0.6-mm spring the corresponding excursions were about 13° and 11°. The thinner of these two springs offered more angular coverage, but the coverage also changed more with distance. A 0.4-mm prototype was fragile during handling and was not included in the angle and velocity summaries.

For a rectangular strip of fixed height and length, the bending stiffness scales with the cube of its thickness. Raising the thickness from 0.5 to 0.6 mm increases this ideal stiffness by a factor of 1.73. The measured change in excursion also depended on the magnet separation. A linear strip calculation alone would miss the change in magnetic torque as the head rotates and the spring deforms.

The time taken to traverse the sector varied even when angular excursion changed little. With the 0.5-mm spring at 50 mm, the forward and return speeds differed appreciably at $4\pi$ rad $s^{-1}$ but approached one another near $10\pi$ rad $s^{-1}$. The latter condition was selected for bench operation. Similar mean speeds do not imply uniform sampling within either sweep, particularly near reversal.

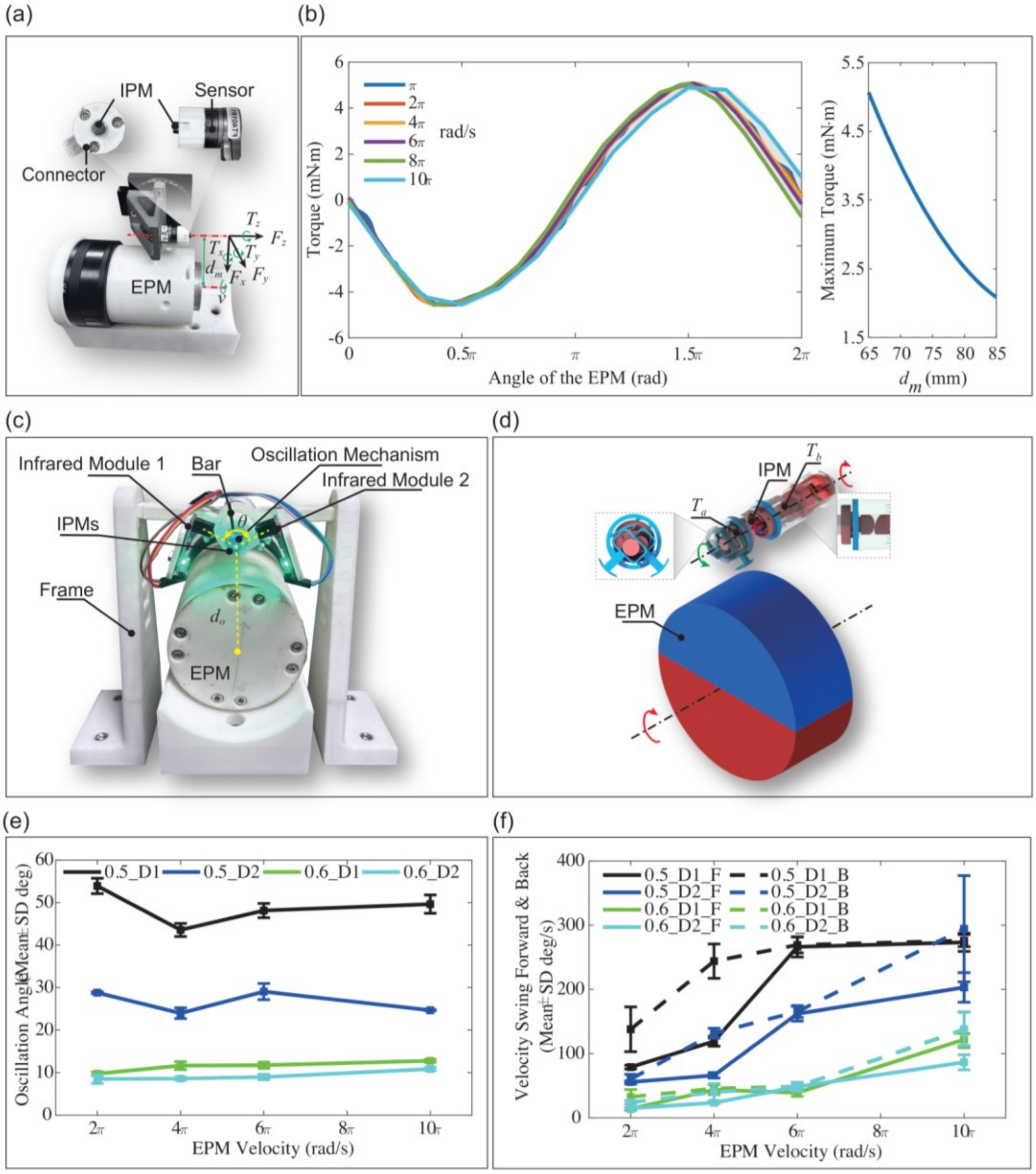

**Fig. 3 | The input torque and the head motion respond differently to drive conditions. a,b,** Torque transducer and measured torque versus driver angle at 65 mm, with peak torque versus separation at right. **c,** Optical interrupters used to time travel between the two extremes. **d,** Load paths to the anchor and axial drive. **e,f,** Angular excursion and mean transit speed for each direction. D1 and D2 denote 50 and 65 mm; 0.5 and 0.6 denote spring thickness in millimetres. F and B denote forward and return travel. Points and error bars reproduce the experimental means and standard deviations.

## Anchor extension increased peak resistance to withdrawal

We mounted excised porcine small intestine on a frame and pulled the capsule through the lumen with a motorized cable. The cable passed around a pulley mounted on the force sensor, allowing us to vary the withdrawal speed independently of leg extension (Fig. 4a,b). The retracted capsule provided a baseline that included contact between the housing and intestine. The photographs show the capsule with the legs retracted and fully extended (Fig. 4c).

At 70 mm $min^{-1}$, peak resistance increased from approximately 0.30 N with the legs retracted to 0.37, 0.60 and 0.76 N at 10, 50 and 100% extension, respectively (Fig. 4d). At 90 mm $min^{-1}$, the corresponding peaks were 0.32, 0.48, 0.59 and 0.84 N. The ordering by extension was the same at both speeds. Raising the withdrawal speed did not increase the peak at every extension.

At full extension the force peaked at approximately 9.4 and 8.6 s for the slower and faster pulls, respectively. By 15 s, it had fallen to 0.53 and 0.65 N (Fig. 4d). At the slower speed, the difference between half and full extension narrowed from 0.17 N at the peak to 0.02 N at the endpoint. At the higher speed, the corresponding difference was 0.20 N at the endpoint. The benefit of full deployment therefore depended on when resistance was evaluated.

At 10 mm of nominal cable travel, resistance with the legs fully extended was approximately 0.73 N at 70 mm $min^{-1}$ and 0.80 N at 90 mm $min^{-1}$. With the legs retracted, the corresponding values were 0.27 and 0.28 N. The ordering changed later in the slower pull. At 15 mm, the trace for half extension lay slightly above that for full extension (0.57 versus 0.53 N). At the faster speed, full extension still gave the higher force at 15 mm (0.78 versus 0.51 N). Thus, the ordering of the peaks did not hold throughout withdrawal.

Comparing the two traces at the same elapsed time also compares different actuator displacements. Over 15 s the nominal cable travel was 17.5 mm at 70 mm $min^{-1}$ and 22.5 mm at 90 mm $min^{-1}$. At the respective full-extension peaks the corresponding travels were about 11.0 and 12.9 mm. These are calculated actuator displacements. The cable and the intestinal wall could take up some of this travel before the capsule moved relative to the mucosa.

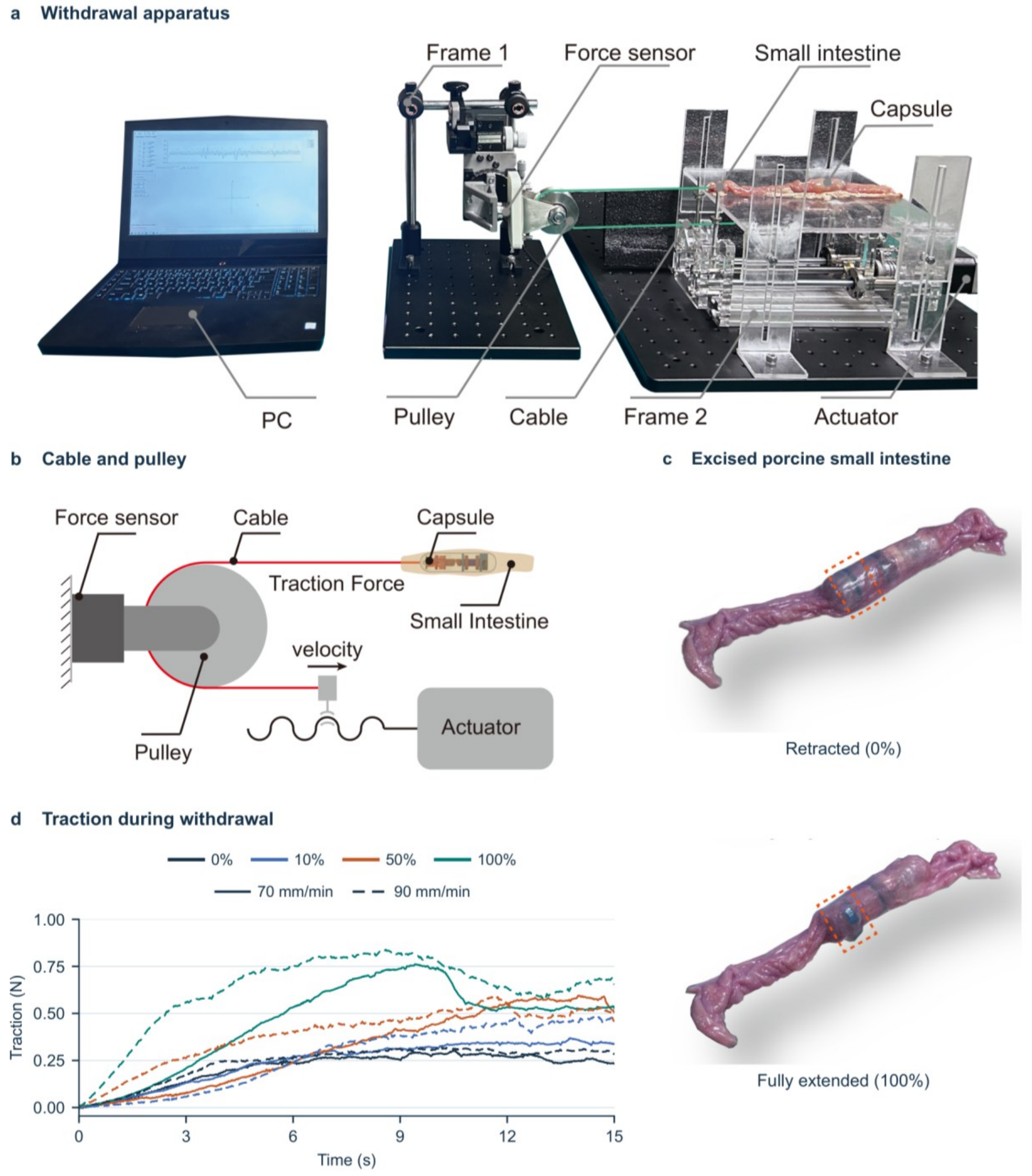

**Fig. 4 | Full extension increases peak withdrawal resistance in excised porcine intestine.** **a,b,** Test rig and routing of the cable around the force-sensor pulley. **c,** Excised porcine small intestine with the legs retracted (top) and fully extended (bottom). Dashed outlines mark the capsule. **d,** Colours indicate leg extension. Solid and dashed lines show withdrawal at 70 and 90 mm $min^{-1}$, respectively. Each curve represents one digitized trace. Supplementary Table S3 lists the extracted values.

## In vivo OCT of the porcine colon and vagina

For the imaging experiments we fitted the head with a ball-lens fibre probe. The fibre coupler directed light from the broadband source through the tether to the probe (Fig. 5a,b). The head swept the focused beam across the transparent window. Each depth profile in the resulting cross-section occupies one column. Because the head changes direction during a cycle, the sequence of columns can traverse the same region twice. We selected a single forward pass for the colon comparison.

We acquired two OCT sequences in vivo, one in the colon and one in the vagina of the same pig (Fig. 5c–h). Each sequence contained 100 frames. We use Colon and Virgin as the acquisition labels in the figures. Virgin denotes the vaginal scan series. We compared the scans with haematoxylin and eosin (H&E) sections from the corresponding sites in the same animal. We could match the sampling sites but could not register individual OCT profiles to the sections.

We compared the forward colon sweep with a longitudinal view of the crypts in the stained section (Fig. 5c,d). The crypts extend from the surface towards a band of smooth muscle at a histological depth of roughly 300–350 μm in the displayed field. The most distinct oval profiles in OCT occupy a shallower interval. Their outlines fade into the surrounding speckle well before a continuous deep boundary can be traced. The scan therefore provides evidence of superficial contrast, with no clear counterpart to the full length of the crypts.

The vaginal section has a different surface contour. A thin, densely stained layer follows the folds of the section above a more lightly stained region. In the corresponding OCT series a dark superficial band gives way to stronger backscatter with depth (Fig. 5e,f). The OCT window provides an approximate reference for depth. Without a common lateral landmark we cannot assign the optical transition to a specific histological boundary.

The two comparisons have different spatial references. In the stained sections we could measure distances along the surface as well as into the tissue. For OCT, the window supplied a nominal depth reference, but the distance travelled by the beam between two retained columns varied over a sweep. We therefore compared how contrast changed with depth and kept the horizontal axes in their original units. The oval profiles in the colon scan and the dark band in the vaginal scan describe the appearance of these fields. Neither observation establishes the identity of a particular gland or cell layer.

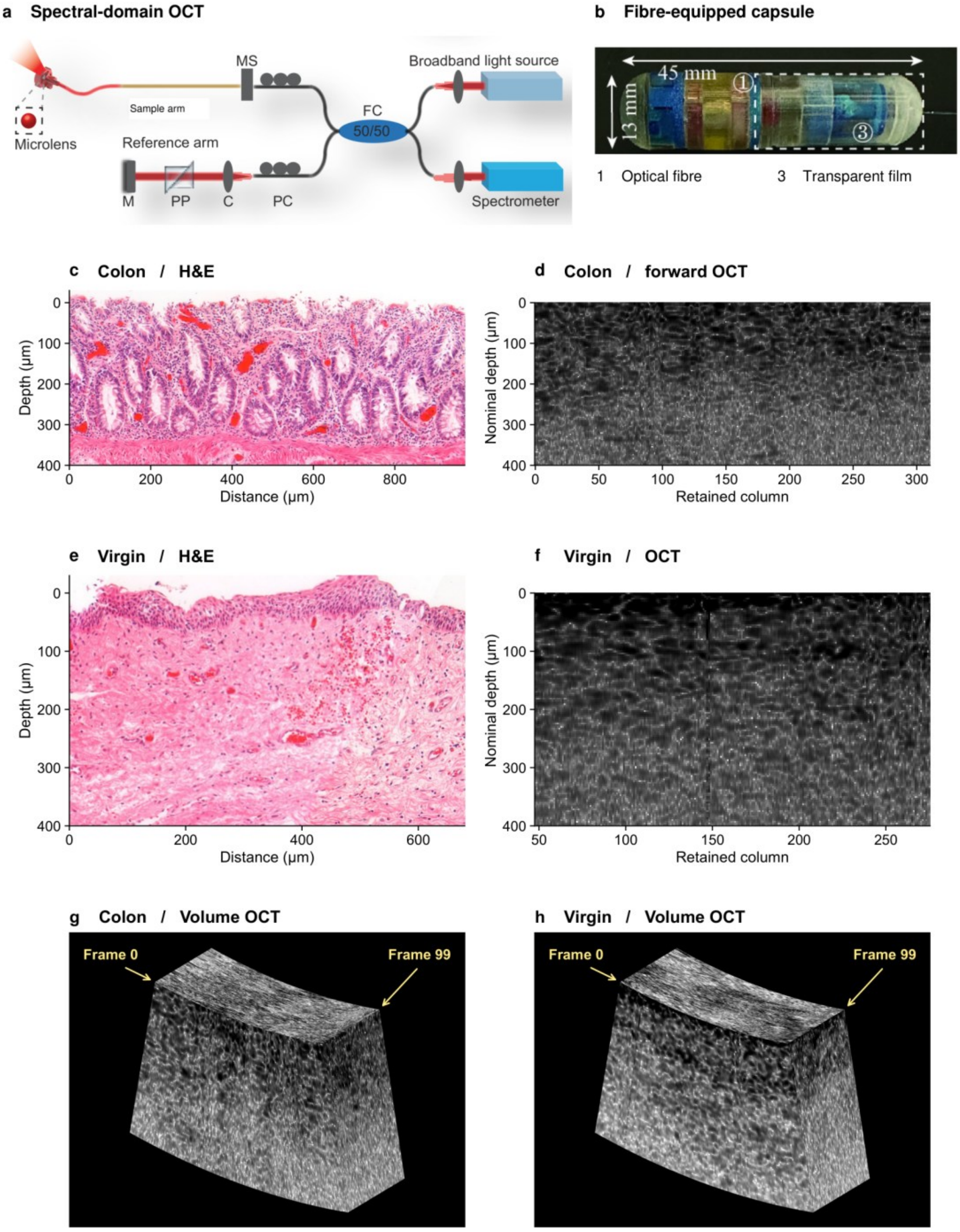

**Fig. 5 | In vivo OCT and histology from the same sites in one pig.** **a,** Spectral-domain OCT system. FC, fibre coupler. PC, polarization controller. MS, mating sleeve. C, collimator. PP, prism pair. M, mirror. **b,** Detail of the fibre-equipped prototype photograph shown in Supplementary Fig. S1. Labels 1 and 3 mark the fibre and transparent film. **c,d,** Colon section stained with haematoxylin and eosin (H&E) and the forward pass of in vivo colon frame 20. **e,f,** Vaginal H&E section and an in vivo vaginal B-scan (Virgin). The two B-scans start below the estimated window interface. The nominal depth scale uses the window thickness (Supplementary Note 4). Horizontal distances are calibrated only in histology. The fields have no common lateral registration. **g,h,** Sector renderings of the two OCT volumes in acquisition order. The front shows frame 0, the right face follows the final sample across all 100 frames, and the curved top shows median intensity over depth offsets 5–25. Arrows indicate acquisition order. The 20° sector is a display convention, not a measured field of view.

## Correspondence between forward and return scans

We first examined a single acquisition cycle to establish which part of the image represented one traversal of the wall. The manually trimmed colon image contained 567 columns. Mapping them back to the sampled sequence placed the reversal between retained columns 310 and 311. The first 311 columns followed the forward pass and the remaining 256 followed the return pass. We reversed the order of the latter for display (Supplementary Fig. S4a,b).

Both passes showed low-intensity oval profiles close to the tissue surface (Fig. 5d and Supplementary Fig. S4b). Their spacing and outlines differed between passes. In particular, the final columns of the forward pass and the first columns of the return pass sample the region around the same reversal. Treating the entire acquisition as a single traverse would place the two passes next to one another and overstate the lateral coverage.

The two passes of the scanner retained different numbers of columns. Across 100 colon frames, the forward sweep contained 102–331 columns and the return sweep contained 166–356 (Supplementary Fig. S4c). We reversed the return sweep and compared linear matching with dynamic time warping. We fitted the nonlinear mapping on rows 135–199 and tested both mappings on rows 210–279.

Time warping improved the correlation in 80 of the 100 frames (Supplementary Fig. S4d). The median correlation across frames rose from 0.020 to 0.043, with a median paired increase of 0.019. Even after alignment, the matched profiles remained weakly correlated at the withheld depths.

The start of the fitting interval lies close to the tissue interface. To assess how much the result depended on this region, we excluded the first 20 fitting rows and repeated the analysis with rows 155–199. We kept the scoring interval fixed. The median correlation after time warping was 0.040, and 80 frames again showed an increase over linear matching. Removing these rows had little effect on the low absolute agreement.

### Sector views of the two in vivo porcine sequences

We assembled the 100 cross-sections in each series into a stack (Fig. 5g,h). For the colon, we retained only the forward pass to avoid placing both traversals of the wall in a single cross-section. We mapped the samples within each sweep onto an arc to illustrate the angular motion of the probe. The front of each sector shows the variation in signal with depth within one scan. The right face shows how the depth profile at the end of the sampled interval changes from frame to frame. The beam position relative to the wall was unknown, so this face need not follow a single anatomical line.

On the upper surface, short streaks in the colon follow individual sweeps, whereas oblique bands in the Virgin series extend across several frames. The superficial contrast depended on the choice of depth reference, particularly in the colon (Supplementary Table S4). The sectors illustrate the order of acquisition. Their curvature does not measure tissue shape, and the bands cannot be assigned to individual glands.

### In vivo imaging of a human fingertip

In a separate scan, we placed the tip of one author’s little finger in the beam path (Supplementary Fig. S6). The B-scan shows a superficial band over a region of different scattering intensity. Several features recur in reverse order across the scan, with unequal lateral widths on the two passes. This example illustrates why a round trip cannot be read as a continuous traverse of a wider field.

## Discussion

The two compliant mechanisms divide the work of the external drive. The clutches route rotation to the legs or to the translating head, while the spiral spring converts the alternating magnetic moment into a bounded angular sweep. This arrangement removes the need to transmit scanning torque through the optical fibre. It leaves a different constraint on the operator. The same field that advances a cam also sets the instantaneous loading of the scanner.

Table 1 compares the functions tested in MAGIC with those examined in earlier capsule studies. We evaluated optical scanning and fluid transport in separate configurations. The dye experiment establishes that fluid reached the wall. It leaves open whether aspiration clears the optical field or improves a subsequent scan.

**Table 1 | Functions tested in capsule imaging and intervention.** Each row compares the experimental objective with the measurement available for MAGIC.

| Function | Previous work | Evidence from MAGIC |
| --- | --- | --- |
| OCT imaging | Oesophageal cross-sections and en face imaging[10,11,12] | In vivo porcine OCT at two sites (Fig. 5) and a human fingertip scan (Supplementary Fig. S6) |
| Beam steering | Motorized scanning and magnetic control of a reflector[13,16] | Angular excursion and mean transit speed under magnetic drive (Fig. 3) |
| Anchoring | Magnetic anchoring and selection of an additional function[8,9] | Withdrawal resistance at four leg settings in excised intestine (Fig. 4) |
| Sampling and delivery | Fine-needle biopsy and mucus clearance for drug delivery[18,19] | Blue ink delivery and mucus aspiration in the fluid configuration (Supplementary Fig. S5) |

The direction switch isolates the two cam outputs, but it leaves the optical head responsive to both directions of rotation. A magnetic reflector can be programmed to revisit a selected region by controlling its angular position[16]. In MAGIC, a command to deploy the legs also moves the beam. A return to the same drive angle can therefore bring the beam back to a different site if the housing shifts during deployment. Tracking a landmark on the wall through this transition would test the spatial repeatability of the complete device.

Prior tethered OCT capsules have used a dedicated mechanism to steer the beam[10,13]. In MAGIC, the choice of axial drive also determines when the angular sweep occurs relative to the cam stroke. Near a turning point of the axial cam, several successive sweeps could sample closely spaced sections. Near mid-stroke, the same acquisition rate would give a larger gap. A reconstruction based on frame number alone would stretch one region and compress another. This is why we evaluated the reciprocal scans before assigning spatial coordinates to a stack.

At full leg extension, peak withdrawal resistance exceeded twice the retracted value at both speeds. The time course changes the interpretation of this result. At 70 $\mathrm{mm\,min^{-1}}$, the force difference between full and half extension fell from 0.17 N at the peak to 0.02 N by 15 s. A bowel wall that deforms before the capsule slips could allow the probe to move even as resistance rises. Measuring capsule displacement during image acquisition would establish how long the anchor holds a given field of view.

The rise and fall of the traction curves are consistent with the wall stretching under load and the contact changing as withdrawal proceeds. A transition from static to sliding friction could contribute to the decline. The force sensor records cable tension and cannot distinguish that transition from tissue relaxation or a change in contact area. In particular, the higher peak at 90 $\mathrm{mm\,min^{-1}}$ with fully deployed legs did not extend to the half-deployed condition. Estimating a single speed-dependent friction coefficient from these traces would conflate these effects.

The shared magnet couples scan coverage to the position of the external drive. At 65 mm the equilibrium model predicted an excursion of 49.5°. The measured excursion with the 0.5-mm spring at $10\pi\ \mathrm{rad\,s^{-1}}$ was about 25°. The model follows a single family of spring deformations and omits friction, damping and inertia. Comparing amplitudes quantitatively also requires a common angular reference and measured spring properties. At short separations, the multiple calculated equilibria provide a reason to measure the head trajectory in both directions before selecting the working distance.

The angular convention alone can change the apparent size of the discrepancy. At 65 mm the calculated extrema were approximately −24.7° and +24.7°, giving a one-sided amplitude of 24.7°. At 50 mm the corresponding amplitude was 42.8° and the full range was 85.7°. The proximity of one of these amplitudes to a plotted experimental value cannot establish agreement without the angular zero and both turning points of the measured trajectory.

The tissue sections help interpret what the two mechanical measurements leave unresolved. A larger angular excursion can widen the field accessible to the probe. It cannot by itself establish the spacing between adjacent depth profiles or the orientation of the scan relative to the crypt axes. A section cut along a crypt can show its full length, whereas a scan crossing it obliquely can intersect only part of that structure. Without a shared landmark, the observed difference in shape cannot distinguish a change in section orientation from loss of contrast at depth.

The OCT measurements pose a related problem. A change in speckle or contrast can reduce correlation even when two profiles sample the same location. The low correlations therefore leave the lateral error unresolved. Imaging a target of known spacing while recording shaft angle and housing position would separate errors in beam steering from motion of the capsule. A study of diagnostic performance would also require registered tissue references[20].

The in vivo scans establish that the rotating field can drive the optical head while the probe images living tissue. The two sequences capture variation in contrast with depth and across sweeps within a single animal. They cannot establish how reproducible these patterns are across animals. The fingertip scan provides a separate example of the effect of scan reversal. In the withdrawal experiments, the force sensor measured resistance in excised small intestine. We did not track capsule displacement relative to the wall during in vivo OCT, so the effect of leg extension on image stability remains unresolved.

The key measurement for a subsequent integrated test is the location of each acquired depth profile relative to the wall. A patterned target would provide a lateral reference for the two passes. Simultaneous tracking of the housing and head during withdrawal would then show how much of the residual error comes from slip. Comparing repeated scans with the legs retracted and deployed at the same site would then quantify any change in the ability to revisit a tissue landmark.

# Methods

## Fabrication and transmission

We printed the housing and mechanism components on a Stratasys J826 using VeroCyan, VeroMagenta and VeroClear photopolymers. We bonded the parts with ultraviolet-curable adhesive. The clear printed material limited optical transmission, so we covered the aperture with a transparent film. Supplementary Fig. S1 shows the two assembled configurations.

We fixed the outer end of the three-turn spiral spring to its housing and coupled the central axle to the scanning head. The spring had a height of 2 mm and inner and outer diameters of 1.8 and 9.5 mm. Two axially magnetized N52 cylinders, each 1 mm in diameter and 2 mm long, were mounted with opposite polarities in the head. The head assembly moved on a guide rail that constrained transverse motion during travel along the capsule.

The transmission rotor carried a radially magnetized N52 cylinder 5 mm in diameter and 5 mm long. A ratchet wheel at each end faced the pawls of an intermediate wheel. On the housing side of each intermediate wheel, three stationary compliant pawls engaged the outer ratchet. The slender portion of each pawl flexed as the tooth passed in the free direction. Reversing the orientation of the two assemblies gave opposite locking directions (Fig. 2b and Supplementary Table S1).

## Mechanical model

We used the face-cam geometry to calculate the stroke and torque over a complete turn. Let $\phi$ denote the cam angle measured from maximum compression, $r_1$ the contact radius and $\beta$ the slope of the face. For a linear spring of stiffness $K$ with zero preload, the follower position $h_z$ and the quasistatic input torque $T_z$ are

$$h_z = r_1(1 + \cos\phi)\tan\beta, \qquad T_z = \frac{\mathrm{d}}{\mathrm{d}\phi}\left(\frac{Kh_z^2}{2}\right) = -K(r_1\tan\beta)^2(1 + \cos\phi)\sin\phi. \tag{1}$$

We used $r_1 = 2.5$ mm, $\tan\beta = 0.6$ and $K = 0.08$ N mm$^{-1}$. Negative torque denotes unloading. The work required to compress the spring is the change in stored energy over the rising half-cycle. The maximum absolute torque depends on both the compression and the rate of change of displacement with cam angle.

For the anchoring drive we took the retracted position of each follower as its angular origin. The cam diameter was 4 mm and the eccentricity $d_o$ was 1.5 mm. For a radial reaction $F_r$ opposing extension, the single-follower displacement and the corresponding torque are

$$h_a = d_o(1 - \cos\theta_c), \qquad T_a = F_r \frac{\mathrm{d}h_a}{\mathrm{d}\theta_c} = F_r d_o \sin\theta_c. \qquad (2)$$

These expressions omit friction at the cam faces and guide rails. We evaluated the anchor relation for a unit radial load to separate geometry from the unknown tissue reaction. The measured axial cable force does not enter this calculation.

## Equilibrium calculation for the optical head

For the oscillator, we imposed shaft angles on a structural finite-element model and tabulated elastic energy, magnet centres and magnetization directions. We interpolated this family of poses and added the energies of two point dipoles in the field of a finite, uniformly magnetized cylinder and in each other’s fields. At each driver angle we identified local minima of the resulting scalar energy. We initialized the increasing-angle calculation at the minimum closest to the undeformed pose, then selected the minimum nearest the preceding solution. We separately initialized a decreasing-angle calculation at 360°. The separation series comprised 35, 40, 50, 65 and 80 mm at 1° driver increments. Supplementary Note 2 describes field calibration and numerical sensitivity. The model did not incorporate rate-dependent forces or contact with tissue.

We used a remanent flux density of 1.44 T to calculate the magnetic moments. For each shaft position, the potential included the spring energy, the interaction of each head magnet with the external field and the mutual dipole interaction. We evaluated the field by integrating over the surface of a uniformly magnetized cylinder. Calibration against a finite-element field at 65 mm gave a scale factor of 0.98156 (Supplementary Note 2).

We sampled the driver cycle at 361 angles, including both endpoints. At each distance we recorded the range on the increasing-angle path, the largest absolute difference between paths and the number of angles admitting multiple minima. We repeated the search with a finer angular grid and separately reduced the nominal spacing between structural poses from 5° to 2.5°. This separated errors in locating a minimum from changes in the energy curve being searched.

## Torque and optical-head measurements

A torque motor rated to $20\pi$ rad s$^{-1}$ rotated the radially magnetized N52 EPM (diameter 50 mm, length 50 mm). For torque measurements, we fixed a 5-mm-diameter, 5-mm-long magnet to an ATI Industrial Automation FT 40181 multiaxis force/torque sensor using a printed polylactic acid connector. A translation platform set the centre separation. We recorded the torque about the drive axis as a function of EPM angle and compared the peak across separations.

For the head measurements, we attached an opaque bar to the oscillator and adjusted an infrared interrupter at each end of travel. An Arduino Uno recorded the time between successive crossings of the two limits. For an angular excursion $\Delta q$ and crossing times $t_{\mathrm{F}}$ and $t_{\mathrm{B}}$, the mean speeds were $\Delta q/t_{\mathrm{F}}$ and $\Delta q/t_{\mathrm{B}}$. Timing the crossings resolves the direction of travel but provides no instantaneous velocity within a pass.

We examined springs of thickness 0.4, 0.5 and 0.6 mm. The handling fragility of the thinnest spring restricted the plotted comparison to 0.5 and 0.6 mm. The test conditions combined centre separations of 50 and 65 mm with rotation rates of $2\pi$, $4\pi$, $6\pi$ and $10\pi$ rad s$^{-1}$. We read approximate angle values from the original experimental curves.

## Withdrawal and fluid transport

We supported the excised porcine small intestine on an adjustable frame. A linear actuator pulled a cable attached to the capsule around a pulley mounted on an ATI FT 40181 sensor. The housing remained in contact with the wall in the retracted condition. We used this condition as the reference for tests at 10, 50 and 100% extension. Each setting was tested at 70 and 90 mm $min^{-1}$.

The sensor supports two cable segments. Assuming equal tension on either side and the routing in Fig. 4b, the traction force is $F_T = (F_m - F_e)/2$, where $F_m$ is the sensor reading and $F_e$ is an additive offset. The plotted ordinate already represented traction, so we used it directly. We extracted 938 vertices per trace from the original vector plot and converted them to seconds and newtons using the axis endpoints (Supplementary Note 3). We located the maximum and final value without smoothing. The vertex count reflects how the curves were stored and gives no information about the transducer sampling rate.

For an exploratory comparison at equal nominal travel, we calculated the time to reach a cable travel $d$ in millimetres as $t = 60d/v$ in seconds, where $v$ is the commanded withdrawal speed in mm $min^{-1}$. We linearly interpolated between adjacent plotted vertices at 5, 10 and 15 mm, all within the travel range of both pulls. This calculation assumes constant cable speed from the plotted time origin. We did not measure local wall displacement.

For the fluid experiment, we fitted three silicone tubes (inner diameter 0.3 mm, outer diameter 0.8 mm) and connected them to a KVP04-1.1-24 pump (Kamoer) and separate reservoirs. We supplied blue ink through the outlet to visualize delivery and collected aspirated mucus through the inlet circuit. We assessed visible staining and recovery in the reservoir. An indicator strip gave a qualitative reading only. We did not quantify mucus mass, pH or uptake of the tracer.

## Optical configuration and tissue images

The spectral-domain OCT instrument used a superluminescent diode (MT-850-HP, Superlum) centred near 842 nm with a 3-dB bandwidth of 160 nm. A 50:50 fibre coupler (TW850R5A2, Thorlabs) divided the light between the sample and reference arms. A reflective collimator (RC02APC-P01, Thorlabs) directed the reference beam through two SF11 prisms to a mirror (PF05-03-P01, Thorlabs). The prisms compensated for dispersion imbalance. Two polarization controllers (FPC030, Thorlabs) adjusted the returning fields.

A Cobra-S 800 spectrometer (Wasatch Photonics) collected the interference spectra. Its rated maximum line rate is 250 kHz. At the distal end, a 1,009-mm length of single-mode fibre was spliced to a 200 µm length of coreless fibre. Both fibres had a diameter of 125 µm. The coreless segment expanded the beam before a 250 µm ball lens. The nominal focal length and spot size were 2,184 and 25 µm, respectively[21].

## In vivo acquisition and ex vivo testing

For in vivo porcine imaging, we used the fibre-equipped capsule to acquire OCT sequences in the colon and vagina of one pig. We analysed one 100-frame sequence from each site. Frame number records acquisition order. The two series represent imaging sites, and the 100 frames within a series are repeated observations from one acquisition. We analysed the retained columns and the depth reference separately for each series (Supplementary Note 4).

For the human fingertip scan, one author placed the tip of their little finger in the optical path and set the distance between the external magnet and the capsule centre to 20 mm. We retained both passes of the original scan for inspection (Supplementary Note 6). The fingertip demonstration involved external imaging of skin. The withdrawal and fluid experiments used excised porcine small intestine and were separate from all in vivo scans.

## Selection of OCT and histological fields

We identified the manually trimmed colon image by comparing its pixel values with those of corrected frame 20. We verified the column order against the retained-column map. In the sampled sequence, the last retained forward column was 971 and the first retained return column was 1,001. After trimming, their indices were 310 and 311. We displayed the forward pass in acquisition order and the return pass in reverse order. We used only the forward pass alongside histology (Fig. 5d). Supplementary Fig. S4a maps retained columns to the sampled sequence, and Supplementary Fig. S4b shows the reversed return pass.

To reduce the contribution of the window, we averaged the grey level across each row and located the minimum within rows 130–155. We began the display one row below that minimum. We used rows 140–267 for the colon and rows 146–278 for Virgin. The colon image contains all 311 forward columns. The Virgin image shows columns 48–275 of the 325-column trimmed scan. We retained the original 8-bit grey levels. All row and column indices are zero-based and inclusive. These lateral crops apply only to the B-scans. The stacks use the sampling grids described in Supplementary Note 4.

Tissue for histology was collected from both OCT imaging sites in the same pig. We located the archived haematoxylin and eosin (H&E) fields on the digital slides for the colon and Virgin series. We rotated each field as a rigid image to place the exposed surface near the horizontal and extracted one continuous rectangle. We set the histological scale from the scanner metadata. The nominal OCT scale uses the two upper dark bands as a provisional window reference (Supplementary Note 4). We did not use the apparent spacing of crypts to calibrate the scan or warp the histology to fit the OCT image.

## Reciprocal sweep alignment

For each colon frame, the retained-column map identified the original positions in a sequence of 1,992 columns. We split the sequence at column 996 and reversed the return pass. The split was applied before any horizontal resampling. For the linear comparison we matched fractional positions along each pass.

For dynamic time warping[22], we smoothed each profile within rows 135–199 using a Gaussian kernel with a standard deviation of 1.2 rows, subtracted its mean and divided by its Euclidean norm. The local cost was one minus the normalized dot product. A non-diagonal step added 0.02 to the cost. We set the band half-width to the greater of 35 columns and the integer part of 35% of the longer sweep.

We allowed an alignment path to advance in both sequences or in one sequence at a time. This permits more than one return column to match a given forward column when the retained sample counts differ. To assess sensitivity to the window interface, we repeated the fit over rows 155–199 with the same path constraints and evaluation interval. Both analyses used the same 100 frames.

## Statistical analysis

For each forward column we rounded the mean matched return index to the nearest integer. We withheld rows 210–279 from fitting. Within each sweep we subtracted the lateral mean of each withheld row, calculated Pearson correlations between paired profiles and took the median across forward columns. We report the median of these frame scores and the median of the paired differences. The 100 frames in this alignment analysis came from the single in vivo colon sequence. The analysis was retrospective.

Figure 3 reports means and standard deviations from the experimental plots. Each withdrawal condition contributed one digitized trace. We used descriptive statistics throughout. The available records do not specify the number of independent devices or replicates underlying the error bars in Fig. 3.

We used generative AI tools to help draft and edit the manuscript and to develop code for figure preparation, curve digitization and OCT analysis.

# Supplementary information

## Supplementary Note 1 Assembly and transmission

The capsule contains a transmission magnet and two smaller head magnets. The transmission magnet couples to opposed clutches, whereas the smaller magnets act on the flat spiral spring. The optical and fluidic configurations share a housing and a mechanical drive. The optical fibre or fluid lines connect the head to external equipment. Magnetic actuation therefore eliminates the need for a distal drive motor but does not eliminate the tether.

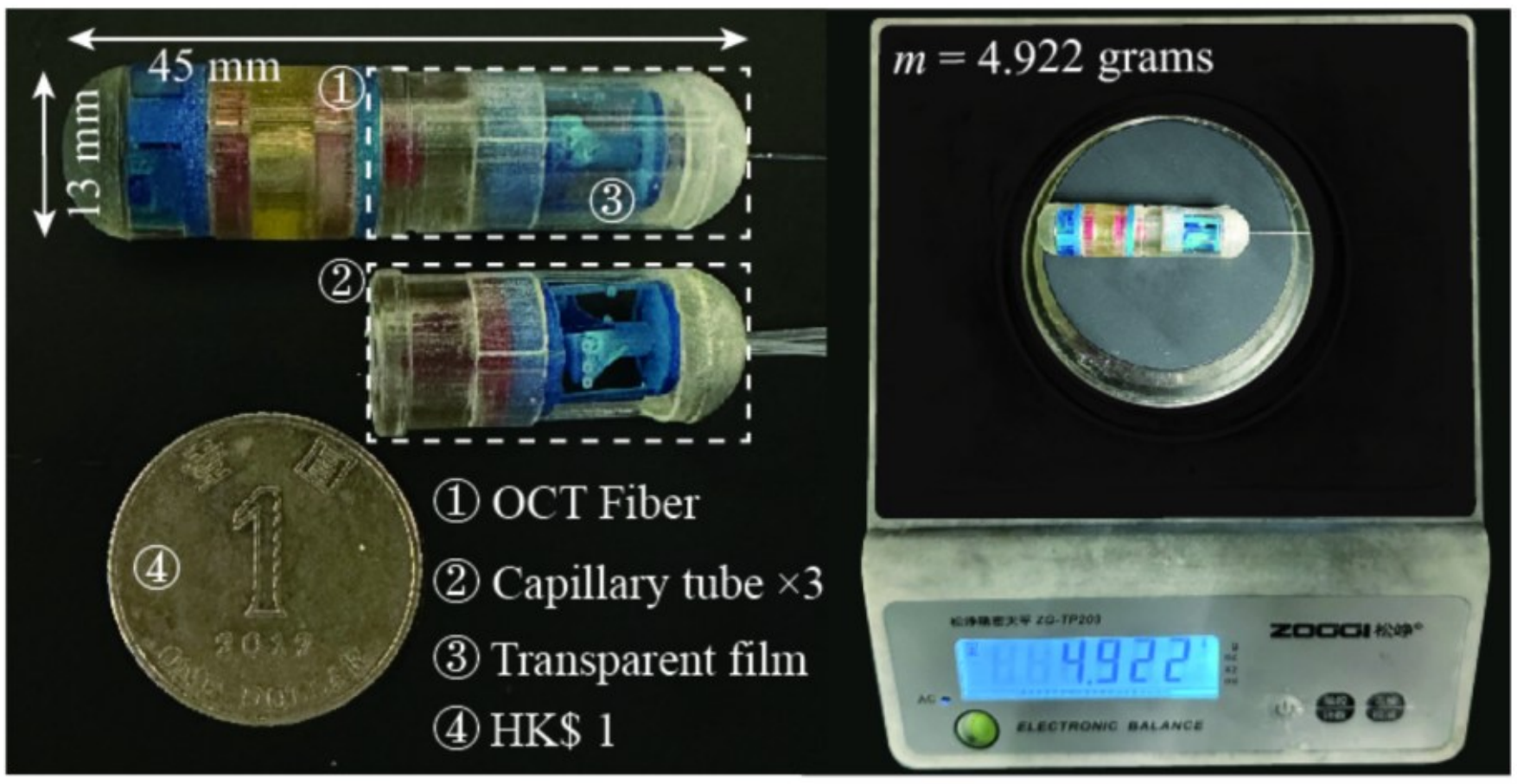

**Fig. S1 | Assembled prototype and mass measurement.** Left, optical fibre and three-capillary configurations, transparent window and size reference. Right, the balance reads 4.922 g for the pictured assembly. The measurement is not a mean over devices.

**Table S1 | Nominal magnet dimensions and magnetization.** The two head magnets have opposite orientations. Dimensions refer to the individual cylinders.

| Component | Diameter (mm) | Length (mm) | Grade | Magnetization |
| --- | --- | --- | --- | --- |
| Head magnet (each) | 1 | 2 | N52 | Axial |
| Transmission magnet | 5 | 5 | N52 | Radial |
| External drive magnet | 50 | 50 | N52 | Radial |

The reduced calculation used a remanent flux density of 1.44 T. This is an input parameter rather than a measurement of a particular magnet. The field calculation concerns the oscillating head. The separate torque test constrained the larger transmission magnet and did not directly measure the torque acting on the paired head magnets.

### Cam displacement and work

For the axial follower, a guide rail constrains motion to the longitudinal direction. A spring maintains contact between the two cam surfaces. Setting $h_z = 0$ at minimum compression, a frictionless face cam with slope $\beta$ and radius $r_1$ gives

$$h_z = r_1(1 + \cos\phi)\tan\beta, \qquad h_{\max} = 2r_1\tan\beta. \qquad (S1)$$

At $r_1 = 2.5$ mm, a nominal rise of 3 mm implies $\tan\beta = 0.6$. For a linear spring of stiffness $K$ without preload, the work of compression and the associated mean input torque over a half-turn are

$$W = \int_0^{h_{\max}} K\,h\,\mathrm{d}h = 1/2\,Kh_{\max}^2, \qquad \overline{T}_z = W/\pi. \qquad (S2)$$

For $K = 0.08\ \mathrm{N\,mm^{-1}}$ this gives $W = 0.36$ mJ and $\overline{T}_z \simeq 0.115$ mN m. This estimate is the ideal work per radian of the loading stroke. It excludes friction, inertia and any preload and cannot predict a rate-dependent torque.

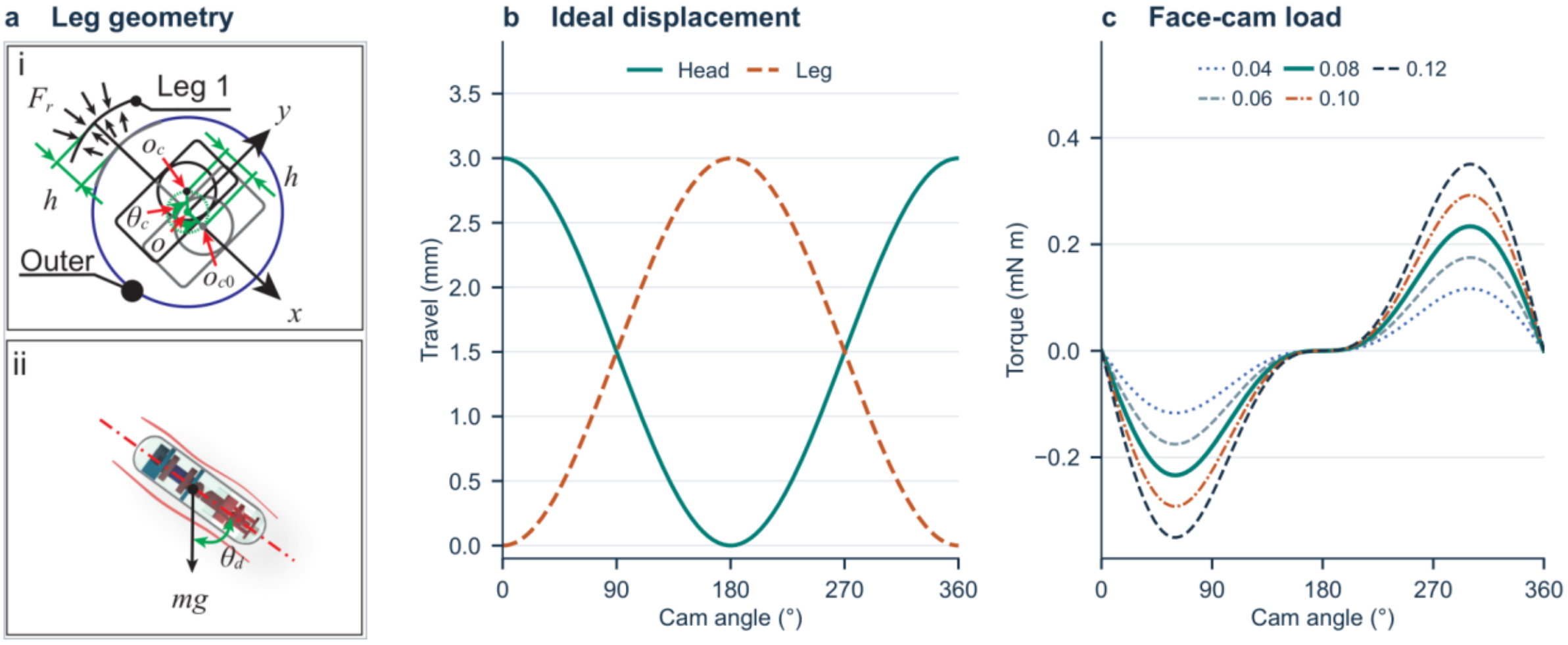

**Fig. S2 | Cam displacement and elastic load over one revolution.** **a,** Leg geometry and orientation relative to gravity. **b,** Nominal head and leg excursions versus their respective cam angles. Each curve has its own angular origin. The cams do not rotate together. **c,** Signed torque $Kh_z\,\mathrm{d}h_z/\mathrm{d}\phi$ for five spring stiffnesses (legend, $\mathrm{N\,mm^{-1}}$). Negative values correspond to spring unloading. These are ideal calculations, not torque measurements.

For a single anchor cam, the eccentricity $d_o$ and shaft angle $\theta_c$ give a displacement $h_a$ and a torque against a resisting force $F_r$:

$$h_a = d_o(1 - \cos\theta_c), \qquad T_a = F_r \frac{\mathrm{d}h_a}{\mathrm{d}\theta_c} = F_r d_o \sin\theta_c. \qquad (S3)$$

Each 4-mm-diameter cam has an eccentricity of 1.5 mm. The ideal maximum travel per follower is therefore 3 mm. The single-follower expression does not determine the net tissue load. If the two output loads differ substantially, the rotor can favour the lower-resistance path during reversal. A measurement of both outputs under controlled loads would be needed to establish a switching margin.

The distinction between work and instantaneous torque is important near reversal. Differentiating the spring energy gives $T_z = -K(r_1\tan\beta)^2(1 + \cos\phi)\sin\phi$. For the nominal spring, the largest absolute torque is 0.234 mN m at $\phi = 60°$ and 300°. By contrast, a leg subject to a constant radial load reaches its largest torque magnitude at 90° and 270°. A constant load of 1 N on one follower would give 1.5 mN m at those positions. This unit-load example is not an estimate of the radial force exerted by the intestine.

# Supplementary Note 2 Oscillator mechanics

## Spring compliance and preliminary geometry sweeps

For a rectangular spring section of height $h$ and in-plane thickness $b$, the second moment of area for in-plane bending is $I = hb^3/12$. A first estimate of the centreline length is $\ell \simeq \pi n(D_o + D_i)/2$. With three turns and diameters of 9.5 and 1.8 mm, this gives approximately 53.3 mm. The nominal height is 2 mm. Under a uniform bending moment $T$, a linear elastic strip with Young’s modulus $E$ has

$$U_{\text{strip}} = \int_0^{\ell} \frac{T^2}{2EI}\,\mathrm{d}s, \qquad q = \frac{\partial U_{\text{strip}}}{\partial T} = \frac{T\ell}{EI}. \qquad (S4)$$

The relation explains why the thickness affects angular compliance strongly. End reactions, contact between turns and a nonuniform moment distribution are excluded. The distance series in the main text instead uses energy evaluated along finite-element poses.

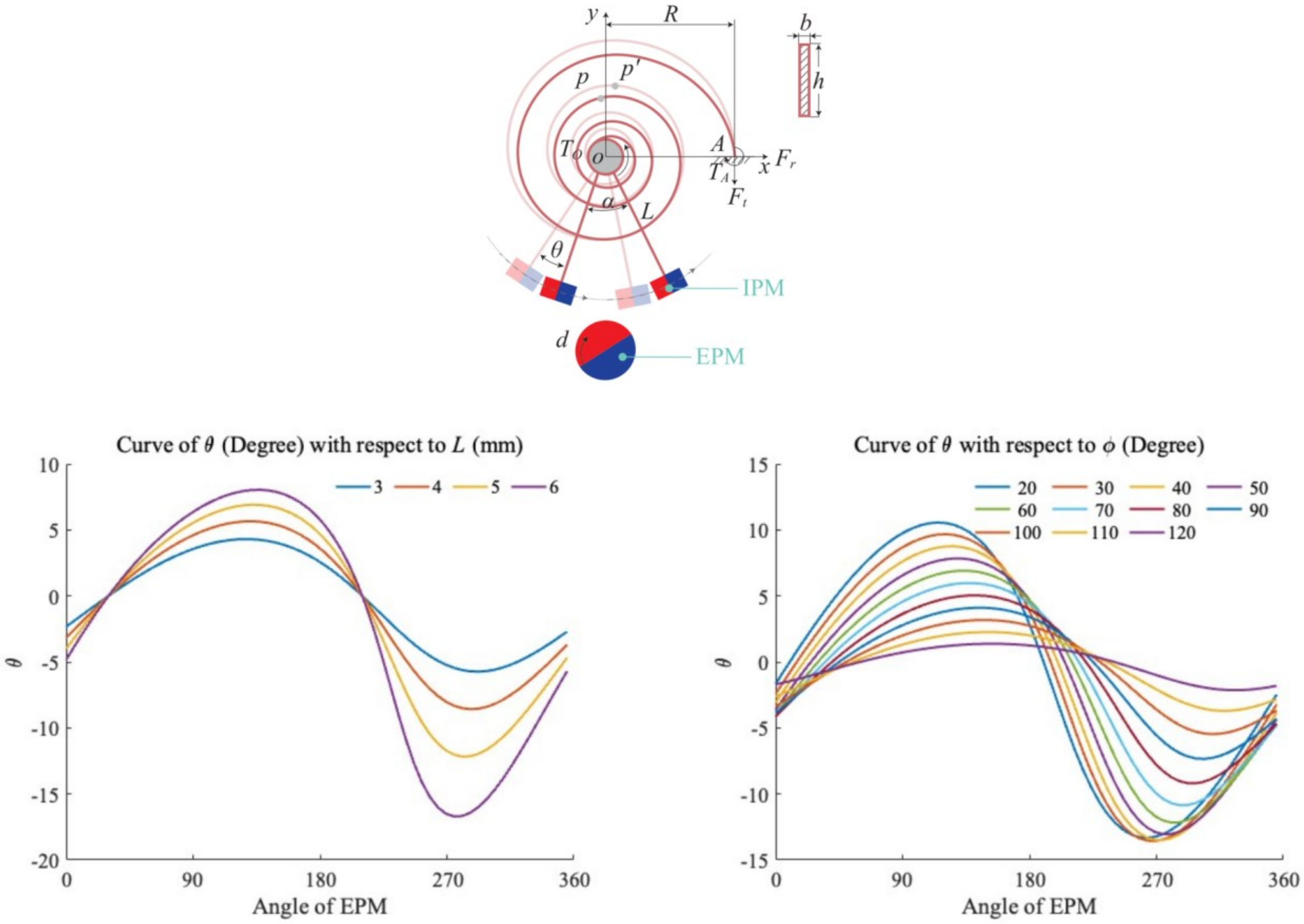

**Fig. S3 | Spring geometry and preliminary design calculations.** Top, enlarged view of the spring and magnet geometry in Fig. 2a. Bottom left, predicted head angle for leg lengths of 3–6 mm. Bottom right, the corresponding design sweep for included angles of 20–120°. In these early design plots $L$ denotes leg length, not the centre separation used for the distance series. These calculations guided the choice of a 5-mm leg and a 60° included angle; they are not measurements or validation data.

## Finite-cylinder field and reduced equilibrium

Let $q$ denote shaft rotation and $\psi$ denote external magnet angle. The model prescribes a structural pose for each $q$ and interpolates its strain energy $U_s$, magnet positions $\boldsymbol{x}_i$ and moments $\boldsymbol{m}_i$. With $r = \|\boldsymbol{x}_2 - \boldsymbol{x}_1\|$ and unit separation vector $\hat{\boldsymbol{r}}$, the potential along this family is

$$
\begin{aligned}
\Pi(q;\psi,d) = U_s(q) &- \sum_{i=1}^{2} \boldsymbol{m}_i(q) \cdot \boldsymbol{B}_{\text{ext}}(\boldsymbol{x}_i(q);\psi,d) \\
&+ \frac{\mu_0}{4\pi r^3}\left[\boldsymbol{m}_1 \cdot \boldsymbol{m}_2 - 3(\boldsymbol{m}_1 \cdot \hat{\boldsymbol{r}})(\boldsymbol{m}_2 \cdot \hat{\boldsymbol{r}})\right]. \qquad (S5)
\end{aligned}
$$

The moment magnitude is approximated by $B_rV/\mu_0$. We used the field of a uniformly magnetized cylinder of radius 25 mm and length 50 mm, evaluated by surface-charge integration. Matching the field to a finite-element reference at 65 mm gave a multiplicative factor of 0.98156 and a relative root-mean-square field discrepancy of 0.049% at the sampled calibration poses. This comparison is not an independent estimate of shaft-angle error, particularly at small separations.

**Table S2 | Continuation and sensitivity of the reduced model.** Range is the peak-to-peak span on increasing driver angle. The count is the number of driver positions with multiple local minima out of 361. Path difference is the largest absolute difference between continuations. Refinement columns report the largest angular change when refining either the pose family or the equilibrium search.

| $d$ (mm) | Range (°) | Count | Path difference (°) | Pose (°) | Search (°) |
| --- | --- | --- | --- | --- | --- |
| 35 | 144.26 | 63 | 149.49 | 0.525 | 0.015 |
| 40 | 121.77 | 25 | 116.55 | 0.345 | 0.015 |
| 50 | 85.68 | 3 | 1.62 | 2.595 | 0.015 |
| 65 | 49.47 | 0 | 0.00 | 1.050 | 0.015 |
| 80 | 28.14 | 0 | 0.00 | 0.780 | 0.015 |

The pose family extended to ±90°. Refining the nominal spacing from 5° to 2.5° while retaining the extra samples near zero changed the selected shaft angle more than doubling the resolution of the equilibrium search. At 50 mm the pose-refinement difference exceeded the difference between the two continuation paths. The small branch separation at this distance should therefore be interpreted cautiously. At 35 and 40 mm the large differences warrant a separate dynamic test. Positive curvature along this one-dimensional family does not establish stability against other modes. The calculation omits contact, finite-size effects of the head magnets and independent deformation under magnetic loads.

# Supplementary Note 3 Withdrawal measurements

The force transducer supports the pulley, not the tissue. The relation between cable tension and the transducer output assumes parallel cable runs and negligible pulley friction. A decline in tension after the peak could reflect sliding of the capsule, relaxation of the tissue or both. The traces do not by themselves distinguish these contributions.

## Digitization and interpretation of the force records

In the archived vector plot, each trace comprised 937 straight segments. We retained both endpoints and every intermediate vertex, giving 938 coordinates per trace. Solid and dashed lines denote 70 and 90 mm $min^{-1}$, respectively. Colour identifies leg extension. For PDF coordinates $(x, y)$ in points from the top left, the axis transformations were

$$t = 15\frac{x - 45.019}{288.658 - 45.019}\ \text{s}, \qquad F = \left[1 - 1.2\frac{y - 400.853}{549.989 - 400.853}\right]\text{N}. \qquad (S6)$$

The abscissa spans 0–15 s and the ordinate spans $-0.2$ to 1.0 N. The plotting program may have simplified the original time series. The number of vertices is not a sampling frequency or a number of independent observations.

**Table S3 | Descriptive values from the plotted records.** Terminal force is the final plotted ordinate, not an estimate of static holding capacity. Values are rounded after peak detection.

| Speed (mm $min^{-1}$) | Extension (%) | Peak (N) | Time to peak (s) | Terminal (N) |
| --- | --- | --- | --- | --- |
| 70 | 0 | 0.30 | 10.5 | 0.23 |
| 70 | 10 | 0.37 | 13.8 | 0.34 |
| 70 | 50 | 0.60 | 14.0 | 0.51 |
| 70 | 100 | 0.76 | 9.4 | 0.53 |
| 90 | 0 | 0.32 | 10.2 | 0.28 |
| 90 | 10 | 0.48 | 14.5 | 0.48 |
| 90 | 50 | 0.59 | 11.7 | 0.46 |
| 90 | 100 | 0.84 | 8.6 | 0.65 |

For full extension, peak resistance was approximately 2.5 times the retracted value at 70 mm $min^{-1}$ and 2.6 times at 90 mm $min^{-1}$. The peak-to-terminal decreases were about 0.23 and 0.19 N, respectively. We calculated differences before rounding the tabulated values. The duration of contact between the legs and the same point on tissue was not measured.

# Supplementary Note 4 Optical sampling and tissue fields

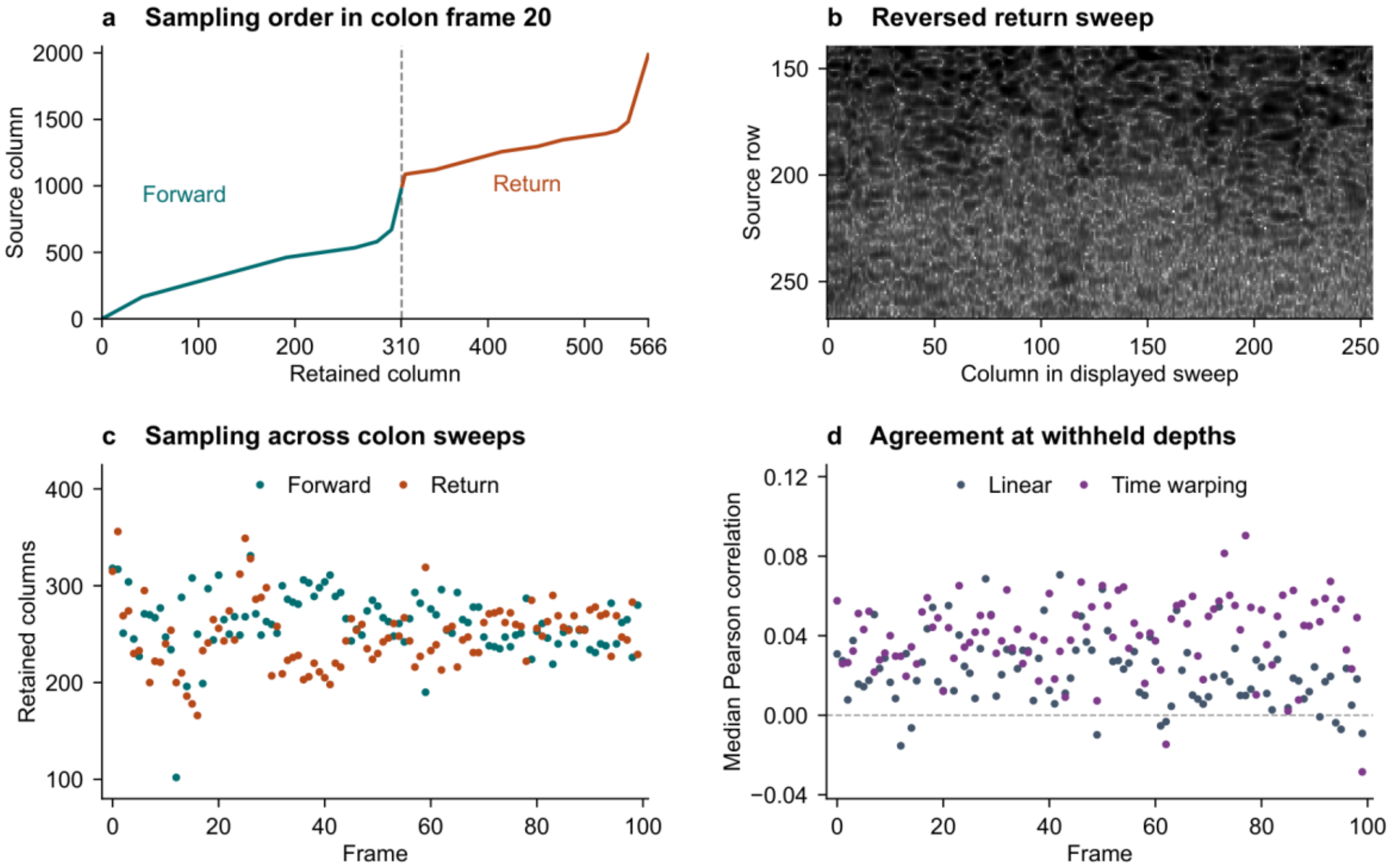

**Fig. S4 | Sampling and agreement between reciprocal colon sweeps. a,** Source indices of the 567 retained columns in colon frame 20. The dashed line marks the boundary between the forward pass (columns 0–310) and the return pass (311–566). Source indices describe acquisition order, not lateral distance. **b,** Return pass from the same frame, reversed for comparison with the forward pass in Fig. 5d. Displayed column zero corresponds to retained column 566. Both passes use source rows 140–267. **c,** Number of columns retained in each direction for 100 frames from one colon sequence. **d,** Median Pearson correlation across paired depth profiles for each frame. Linear matching uses fractional sweep position. Dynamic time warping uses a separate depth interval to estimate the match. Each pair of points represents the same frame.

## Selection of tissue fields

The scanner pixel size was 0.2428 µm at full resolution. We read the fourfold downsampled level and rotated the colon and Virgin fields by 130° and 151° counterclockwise. The respective fields span approximately $972 \times 430$ and $680 \times 430$ µm. The surface curvature remains visible.

Figure 5d uses retained columns 0–310 from frame 20. The next column belongs to the return pass. Displaying both passes in a single strip would introduce a reversal within the field. No common fiducial identifies an individual crypt in both modalities.

## Depth reference for OCT

The centres of the first two dark bands are 64 rows apart in the colon scan and 66.5 rows apart in the Virgin scan. Assigning these intervals to a nominal 200 µm window yields 128 and 133 rows per 400 µm, respectively. The first band meets the edge of the image. Its full width, the identity of both interfaces and the tissue refractive index remain uncertain. The OCT axis gives window-equivalent depth and should not be used to measure gland length.

## Sector rendering of 100 sequential OCT frames

Each stack in Fig. 5g,h has three axes, corresponding to sample index within the sweep, depth row and frame number. For the colon, we retained source columns below 996 and selected the nearest column at 256 evenly spaced positions along each forward sweep. The retained-column maps for frames 0–30 and 31–99 came from successive processing stages. Of the 100 sweeps, 46 contained fewer than 256 columns, so some positions in these sweeps repeat a measured column. We excluded the return pass from the stack.

For the Virgin series, the archived reconstruction excluded the leftmost 30% of each corrected frame to reduce the contribution of the presumed turnaround region. The remaining 143–216 columns were linearly resampled to 142 positions. Integer shifts aligned the estimated interface after smoothing its position with a 15-sample moving median and a 9-sample moving mean. No shift exceeded four rows, so all 128 displayed rows lay within the measured depth range.

We applied the same depth-reference rule as for the B-scans. We averaged intensity across the full corrected colon frame or the registered Virgin frame at each depth. The row immediately below the minimum in rows 130–155 defined the origin for the entire frame. These zero-based origins ranged from 136 to 153 in the colon and from 144 to 151 in the Virgin series. For example, the origin in colon frame 20 was row 140, matching the upper boundary in Fig. 5d. The curved top at frame 20 uses rows 145–165.

We retained offsets 0–127 below each origin. In frame, depth and sample order the stacks contained $100 \times 128 \times 256$ values for the colon and $100 \times 128 \times 142$ for Virgin. We displayed frame 0 on the front face. The right face contains the last sample at every depth in frames 0–99. We set black and white for these two faces at the 1st and 99.5th percentiles of each stack. On the top face, each sample is the median across depth offsets 5–25, mapped to grey levels using the 1st and 99th percentiles of that surface. The top summarizes a band of data and does not depict surface relief.

For display, we mapped the first and last samples of every sweep to −10° and +10°, with equal angular steps in between. Depth rows ran radially outwards from radius 1 to 1.30. Frames 0–99 spanned 0.15 along the cylinder axis at equal intervals. These dimensionless ratios and the sector angle define the rendering only. We used nearest-sample mapping and orthographic projection. Neither the beam angle at each sample nor the interframe displacement was measured. The two depth references can select different tissue layers. Local surface relief and residual interface contrast can influence the texture. These views do not establish gland spacing, scan area or differences in absolute brightness between tissues.

## Sensitivity to the depth reference

We compared each projected line with a second projection of the same frame, holding the lateral grid and band width fixed. For the alternative colon reference we used the first row in the range 115–159 with a lateral mean below 70 on the 8-bit scale after resampling. If no row met this condition we used the minimum in that interval. The alternative Virgin reference was fixed at registered row 146. Both alternatives used offsets 5–25 from their respective origins.

**Table S4 | Effect of changing the projection depth.** The shift is the starting row of the upper-surface band in Fig. 5g,h minus that under the alternative rule. Each correlation compares the two lines of projected intensities within one frame before display scaling. Values in brackets are the 25th and 75th percentiles across 100 frames per sequence.

| Series | Shift range (rows) | Median shift (rows) | Median Pearson $r$ [quartiles] |
| --- | --- | --- | --- |
| Colon | $+5$ to $+15$ | $+8.5$ | 0.629 [0.467, 0.707] |
| Virgin | $-2$ to $+5$ | 0 | 0.960 [0.933, 1.000] |

The larger depth shifts in the colon reduced the overlap between the two sampled bands. The two series also differ in registration. These correlations describe sensitivity to processing within a sequence. They do not measure tissue stability or provide an independent check of the surface location.

# Supplementary Note 5   Fluid delivery and aspiration

The fluid configuration used the same housing and magnetic drive as the scanning configuration. Three capillaries occupied the working channels in place of the imaging fibre. An external pump supplied a visible tracer to the outlet and provided suction to the collection circuit. The separate reservoirs allowed us to inspect the material recovered from the lumen.

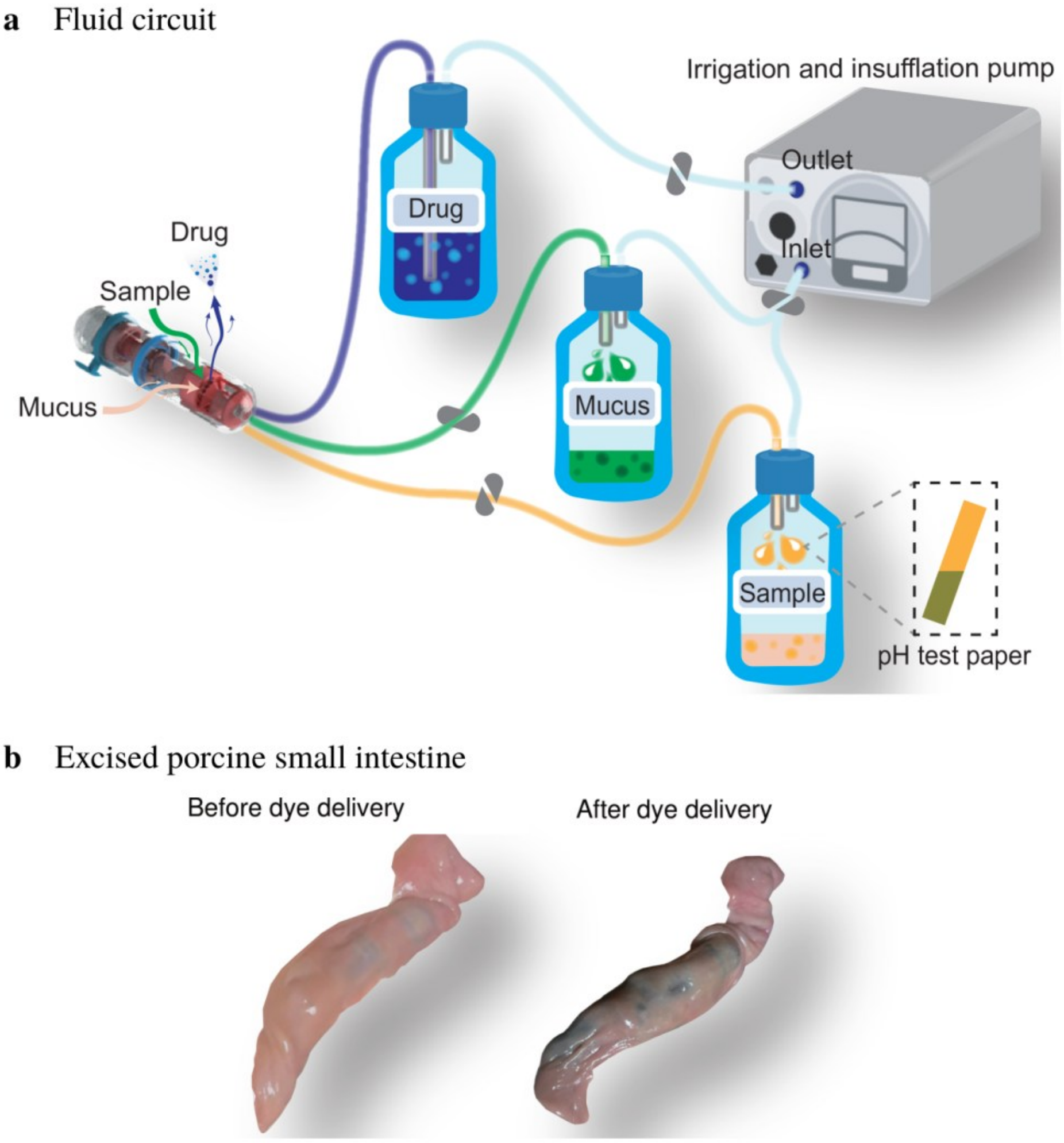

**Fig. S5 | Fluid access through the capsule head. a,** Pump, capillaries and reservoirs. The line labelled Drug carried blue ink. The schematic shows the proposed routing for fluid collection. The test strip provided a qualitative indication of pH. **b,** Appearance of the intestinal segment before and after delivery. The staining indicates where the tracer reached the tissue.

We observed blue staining near the capsule and recovered mucus by aspiration. The indicator strip suggested a weakly alkaline sample, but no numerical pH value was recorded. We did not quantify tracer uptake, the volume recovered or the effect of aspiration on subsequent imaging. These experiments do not establish drug delivery efficacy or biopsy performance.

# Supplementary Note 6 In vivo OCT of a human fingertip

The fingertip scan illustrates a single round trip of the optical head across a skin surface. The external magnet drove the head while the fingertip was positioned over the optical window. The magnet-to-capsule centre distance was 20 mm. This geometry differs from the intraluminal configuration used for the porcine scans.

**a Fingertip positioning**

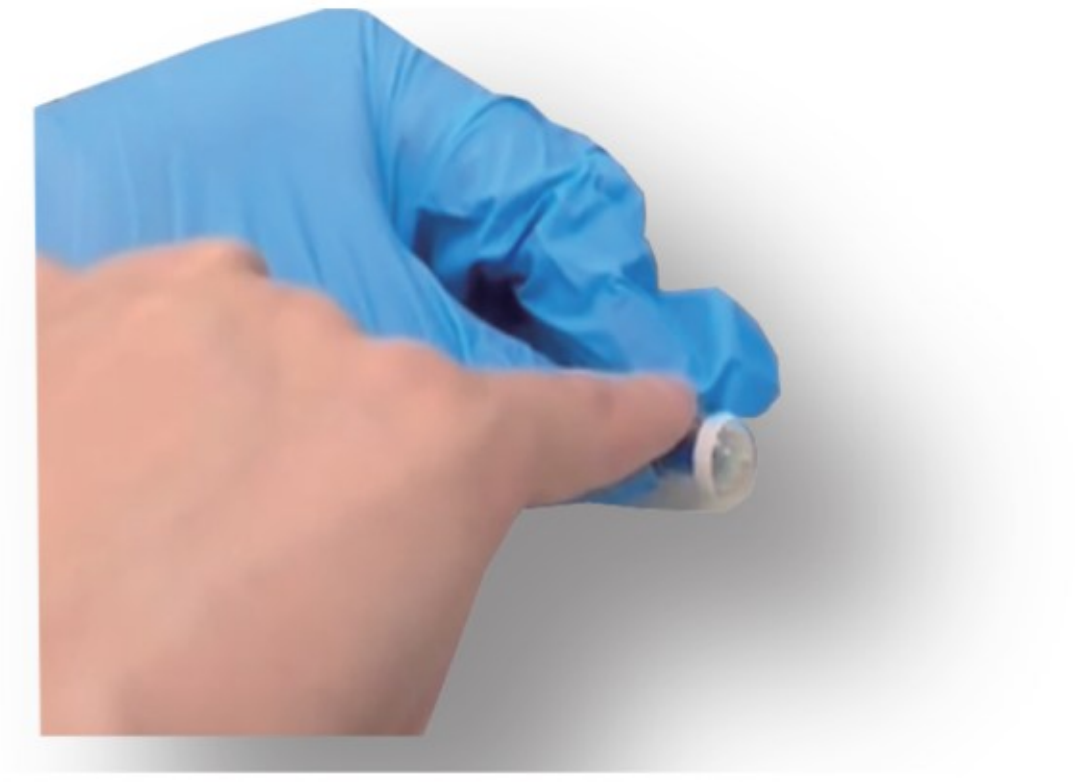

**b Human little finger / In vivo OCT**

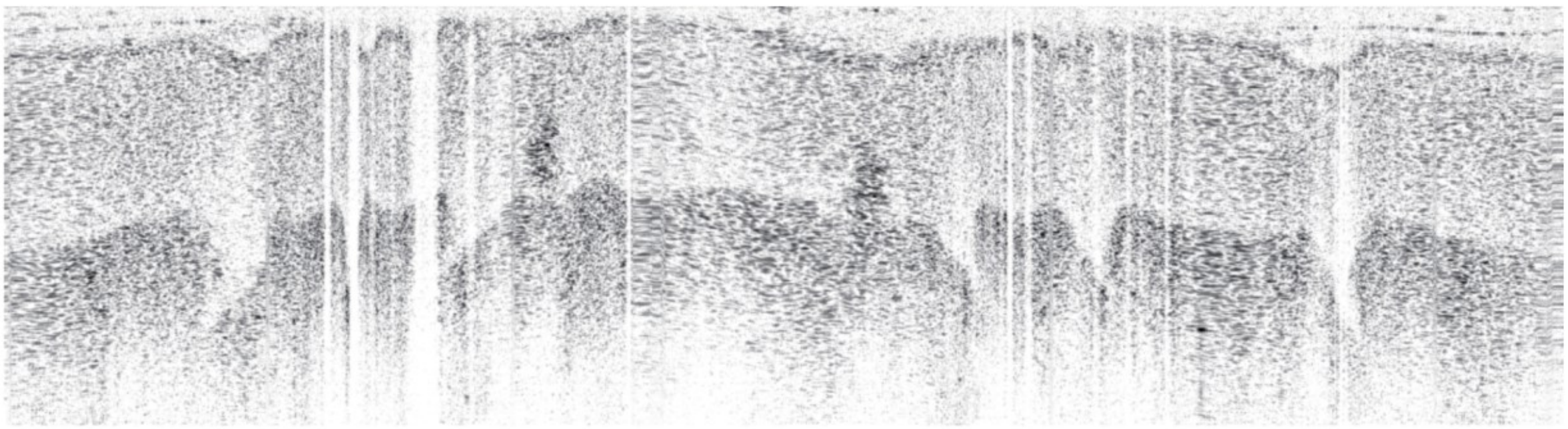

**Fig. S6 | Magnetically driven OCT of a human fingertip. a,** Position of the fingertip relative to the capsule. **b,** Archived OCT image in acquisition order. Both directions of the sweep are shown. The superficial window band was excluded from the display. Horizontal position denotes sample order and has no calibrated distance scale.

The archived demonstration figure contained a grey-scale image beneath a colour overlay and anatomical annotations. We used the underlying image, retaining all 1,280 columns and rows 76–419 of the 420-row image (zero-based). We excluded the upper window region by visual inspection. We did not apply the porcine depth calibration to the fingertip or stretch either pass to match the other.

The two passes show differences in apparent feature width. The available image does not supply the instantaneous beam angle needed to convert the column index into distance along the finger. We therefore made no measurements of skin thickness or duct spacing from this image.